\documentclass[%
 reprint,
 amsmath,amssymb,
 aps,
]{revtex4-2}

\usepackage{graphicx}
\usepackage{dcolumn}
\usepackage{bm}
\usepackage{xcolor}
\usepackage{siunitx}
\usepackage[version=4]{mhchem}
\usepackage{subcaption}
\usepackage{ragged2e}

\newcommand{\HB}[1]{\textcolor[rgb]{1,.5,0}{\small \sf [HB: #1]}}

\begin{document}

\preprint{APS/123-QED}

\title{Tuning crista membrane spontaneous curvature through cardiolipin protonation }

	\author{Yorgos Chatziantoniou}
	\affiliation{UMR CNRS Gulliver 7083, ESPCI Paris, PSL Research University, 75005 Paris, France}%
	\author{Hélène Berthoumieux}
	\email{helene.berthoumieux@espci.psl.eu}
	\affiliation{UMR CNRS Gulliver 7083, ESPCI Paris, PSL Research University, 75005 Paris, France}%
    \author{Matej Kandu\v{c}}
	\email{matej.kanduc@ijs.si}
	\affiliation{Jo\v{z}ef Stefan Institute, Jamova 39, 1000 Ljubljana, Slovenia}%

\date{\today}

\begin{abstract}
 The mechanical properties of cristae membranes play an important role in mitochondrial function. Using all-atom molecular dynamics simulations, we measured the spontaneous curvature of model cristae membranes, focusing on cardiolipin (CL), a key mitochondrial lipid. We designed asymmetric membranes in which two halves with opposite lipid asymmetry are joined into an S-shaped periodic membrane, allowing spontaneous curvature to develop under periodic boundary conditions and to be determined directly from the membrane shape, without relying on pressure-tensor-based methods. Measuring the curvature of these S-shaped membranes as a function of CL concentration and protonation state, we find that mono-deprotonated CL (HCL$^-$) induces a negative spontaneous curvature whose magnitude grows with CL content (up to \qty{-0.055}{\per\nano\metre}, i.e.\ a radius of $\approx$ \qty{18}{\nano\metre}), whereas doubly deprotonated CL (CL$^{2-}$) yields near-zero or slightly positive curvature. Cardiolipin protonation thus provides a potential mechanism for regulating cristae membrane shape, with implications for cristae morphogenesis.
\end{abstract}

\maketitle

SIGNIFICANCE: ATP synthesis occurs in the invaginations of the mitochondrial membrane. Cardiolipin (CL), a protic lipid found almost exclusively in these bioenergetic membranes, plays a key role in shaping these structures, which contain highly curved and flat regions separated by just a few nanometres. Here, we demonstrate that the curvature of model cristae membranes depends strongly on the concentration of CL and its protonation state. This dependence can be understood in terms of a competition between the cone-like molecular geometry of CL, which favors negative curvature, and electrostatic repulsion between its headgroups, which counteracts this tendency. This balance is modulated by protonation. Our results show that membrane curvature can be regulated by changing lipid protonation without changing lipid composition.


\section{Introduction}

\begin{figure*}
  \includegraphics[width = \textwidth]{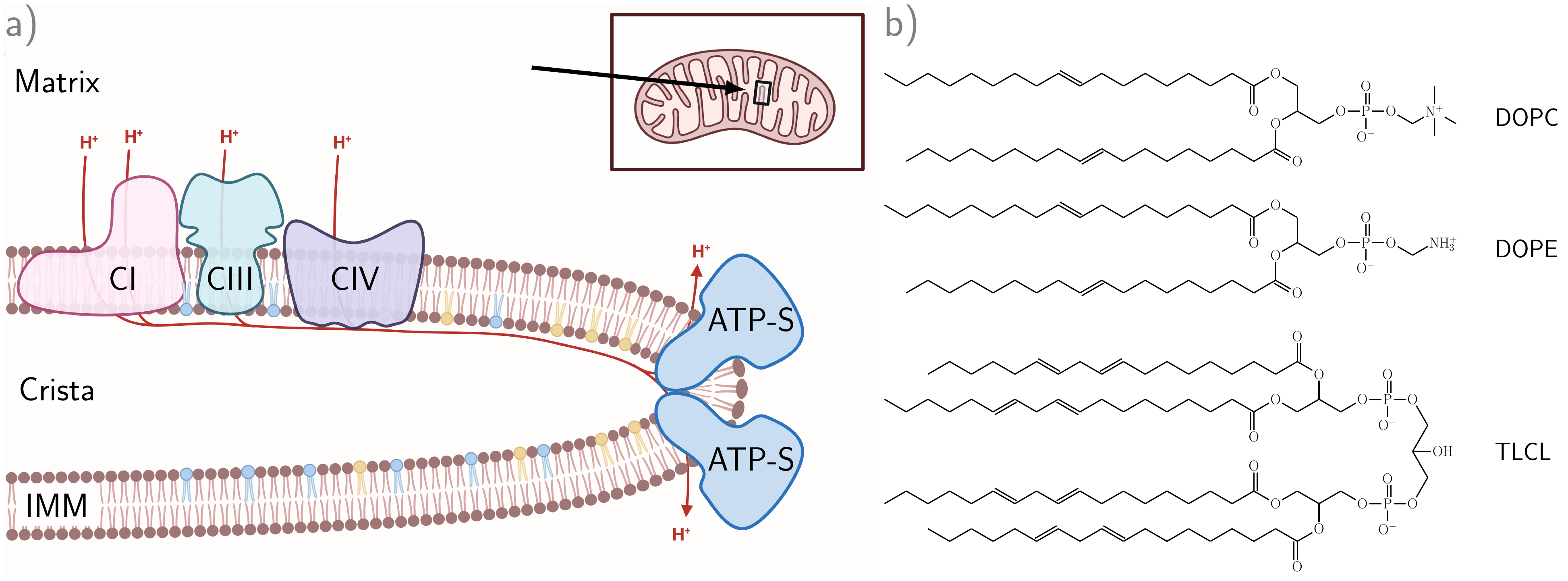}
    \caption{\justifying Crista membrane. (a) Sketch showing a cross-section of a crista, including the lipids that constitute the membrane and the transmembrane proteins that perform OXPHOS. The membrane proteins  CI, CIII, and CIV represent the respiratory complex.\cite{respiratory_complex}  The inset shows a whole mitochondrion, with the black rectangle indicating the crista enlarged in the main panel.  (b) Chemical structures of the three main lipid species considered in this work: DOPC, DOPE, and TLCL.}\label{fig:crista}
\end{figure*}

Many important processes occur in mitochondria. A major one is cellular ATP production via oxidative phosphorylation (OXPHOS), which takes place in nanometric invaginations of the inner mitochondrial membrane, known as cristae.\cite{cogliati2016mitochondrial} The cristae are bioenergetic units using a protonmotive force (PMF), {\it i.e.} an electrochemical proton gradient through the crista membrane,~\cite{mitchell1961coupling} to power ATP synthesis.
The morphology of these units can adapt to the physico-chemical conditions triggered by metabolism.\cite{mannella2006structure} Under conditions of high ATP production rates, the cristae membrane presents highly curved tips, relatively flat lateral regions, and narrow, neck-like junctions that connect them to the rest of the inner membrane, as shown in the sketch of Fig.~\ref{fig:crista}a. The strong link between crista morphology and mitochondrial function highlights the importance of understanding the physical mechanisms that control membrane shape.\cite{cogliati2016mitochondrial,vanderlaan2016} Here, we focus on the contribution of the lipid membrane to crista plasticity.

 As sketched in Fig.~\ref{fig:crista}a, the lipid composition of this membrane is dominated by two zwitterionic phospholipids,   phosphatidylethanolamine (PE) and phosphatidylcholine (PC), and an anionic phospholipid, cardiolipin (CL), which typically accounts for approximately 15-20\% of the mitochondrial inner-membrane lipid content.\cite{DAUM1997103, HORVATH2013590} The chemical structures are given in Fig.~\ref{fig:crista}b. CL is an important component of bioenergetic membranes and is almost exclusively found in mitochondrial membranes.\cite{PARADIES2014408}

CL differs from usual phospholipids: two phosphatidyl groups linked by a glycerol moiety and four hydrocarbon chains~\cite{PARADIES2014408}. This gives CL distinct packing properties and enables interactions with key OXPHOS proteins, including respiratory complexes, ATP synthase, and cytochrome $c$~\cite{hugentobler2020}. CL also influences membrane organization and curvature, contributing to the formation and stabilization of the highly curved regions characteristic of cristae~\cite{vanderlaan2016}.

Several factors point to an asymmetric distribution of CL between the two
leaflets of the crista membrane.\cite{DAUM1997103,joubert2021} The intrinsic cone-like geometry of CL,
favourable lipid–lipid interactions, and protein–CL complexes could all enrich
CL in the crista-lumen leaflet, where it would modify the local spontaneous
curvature and help stabilize the characteristic crista morphology.
Spontaneous curvature is a central parameter in the continuum description of membrane elasticity introduced by Helfrich~\cite{helfrich1973elastic}.

Beyond its favoured cone-like shape, cardiolipin may participate in regulating membrane curvature through its acid--base properties. Cardiolipin is a diprotic phospholipid that undergoes two
successive acid–base equilibria. The pKa of the second deprotonation,
\begin{equation}
\ce{HCL^- + H2O <=> H3O+ + CL^{2-}}
\qquad K_{a2}, \nonumber
\end{equation}
and, consequently, the existence of the protonated HCL$^-$ form under physiological conditions remain controversial, with reported values of the second pKa differing substantially between studies~\cite{sparr,SATHAPPA20161362}. Experimental evidence nonetheless
suggests that protons can accumulate locally at the crista membrane without
substantially acidifying the crista lumen~\cite{rieger2014lateral, toth2020kinetic}, consistent with previously reported interfacial proton transport phenomena~\cite{heberle1994, heberle2000,serowy2003, variyam24}. In this picture, the local pH at the crista membrane interface could become acidic enough to shift the protonation equilibrium of cardiolipin, allowing both mono-deprotonated HCL$^-$ and doubly deprotonated CL$^{2-}$ forms to coexist within the membrane.

 {\it In vitro} studies on model mitochondrial membranes~\cite{khalifa2011}, later modeled using a pH-dependent Helfrich model~\cite{patil2020,mendes2023,yorgos_26}, have shown that acidic conditions induce regions of high local curvature.  More recently, molecular dynamics (MD) simulations have shown that interfacial protons modulate the curvature of CL$^{2-}$-containing membranes by strongly interacting with CL.\cite{konar2023} This suggests that the HCL$^-$/ CL$^{2-}$ balance could act as a fine-tuning
mechanism regulating the mechanical properties of the crista membrane in
response to energy production.
 
The curvature of simple binary CL/PE and CL/PC membranes modeled with coarse-grained models has been measured for different pH values~\cite {doi:10.1021/ct900654e} using the first moment of the lateral pressure profile across the membrane~\cite{rozycki2015spontaneous, konar2023}. The authors conclude that the curvature of CL-membranes depends on pH. However the coarse-grained representation does not explicitly resolve atomistic interactions that may be important for describing the effect of CL protonation. Moreover, pressure-tensor-based curvature measurements suffer from
ambiguities linked to the non-uniqueness of the microscopic local stress tensor
in inhomogeneous systems.~\cite{schofield1982statistical, varnik2000molecular}.

In this study, we therefore combine all-atom MD simulations with direct
curvature measurements. We first quantify the effect of the CL protonation
state, then measure the curvature directly using asymmetric membranes (the
S-bilayer geometry~\cite{wang2013measuring}), and finally consider compositions representative of
cristae~\cite{doi:10.1021/ct900654e}. One leaflet contains a ternary PE/PC/CL mixture with varying CL
content and protonation state and an equimolar PE/PC ratio; the other is a reference leaflet of fixed
equimolar PE/PC. We show that changing the protonation state of cardiolipin can shift the spontaneous curvature of such an asymmetric membrane from nearly vanishing to strongly negative, corresponding to curvature radii of a few tens of nanometres. This
highlights the key role of CL in crista plasticity.

The work is organized as follows. We first introduce the simulation methods,
then characterize the geometry of the asymmetric membranes, extract the
spontaneous curvature from these geometries, and conclude.



\section{Methods}

\subsection*{All-atom simulations}

Atomistic MD simulations were used to investigate the effect of cardiolipin concentration and protonation state on the spontaneous curvature of lipid bilayers. The membranes consisted of  1,2-dioleoyl-glycero-3-phosphatidylethanolamine (DOPE), 1,2-dioleoyl-glycero-3-phosphatidylcholine (DOPC), and tetralinoleoyl cardiolipin (TLCL); see Fig.~\ref{fig:crista}b. Lipid topologies were generated with CHARMM-GUI and described using the CHARMM36 force field~\cite{charmm36}. Water was represented explicitly using the TIP3P model~\cite{jorgensen1983comparison}. To reproduce physiological ionic conditions, the systems contained Na$^+$ and Cl$^-$ ions, described using the CHARMM36 force field~\cite{charmm36}.

Two classes of membranes were simulated: symmetric bilayers, used to characterize membrane properties, and asymmetric bilayers (hereafter referred to as {\it S-bilayers} because of their characteristic S-shape), used to determine the spontaneous curvature.

Simulations were performed with GROMACS 2025.4 using an integration timestep of 2 fs.
LJ interactions were truncated at \qty{1.2}{\nano\meter}, with a force-switch function applied between 1.0 and \qty{1.2}{\nano\meter}. Long-range electrostatic interactions were treated using the particle--mesh Ewald (PME) method~\cite{PME1, PME2}  with a real-space cutoff of \qty{1.2}{\nano\meter}.
 Temperature was set to \qty{300}{\kelvin} using the velocity-rescaling thermostat with a coupling time constant of \qty{1}{\pico\second}. 
The pressure was maintained at \qty{1}{\bar} using an isothermal compressibility of $\qty{4e-5}{\per\bar}$ and a time constant of \qty{5}{\pico\second}. Symmetric bilayers were simulated with semi-isotropic C-rescale pressure coupling~\cite{bernetti2020pressure}. For the S-bilayers, anisotropic Parrinello--Rahman pressure coupling~\cite{parrinello1981polymorphic} was employed, with the box length fixed along the $y$ direction.

All systems were equilibrated for \qty{50}{\nano\second}. Production simulations were then carried out for \qty{100}{\nano\second} for both symmetric membranes and S-bilayers.



\subsection*{S-bilayer geometry}

\begin{figure*}
    \centering
    \includegraphics[width=\linewidth]{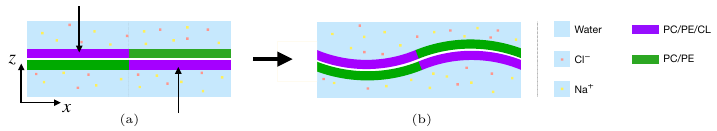}
    \caption{\justifying Construction of the S-bilayer geometry.
(a) The S-bilayer is constructed by joining two identical asymmetric bilayers, one of which is flipped upside down. Each bilayer consists of a reference leaflet composed of a 1:1 mixture of PE and PC (green) and a CL-containing leaflet composed of a PC/PE/CL mixture (purple, indicated by arrows). (b) Upon equilibration, the membrane relaxes into the characteristic S-shaped configuration. The two membrane halves have equal but opposite preferred curvatures, allowing the spontaneous curvature of the asymmetric bilayer to be determined while preserving periodic boundary conditions.}
    \label{fig:sbilayer}
\end{figure*}

A nonzero spontaneous curvature arises from an asymmetry between the two membrane leaflets. In a uniformly asymmetric bilayer, however, periodic boundary conditions prevent the membrane from adopting its preferred curvature because it must remain continuous across the simulation box. To overcome this limitation, we employ the S-bilayer geometry introduced by Wang et al.~\cite{wang2013measuring} and illustrated in Fig.~\ref{fig:sbilayer}. To our knowledge, this approach has not previously been used to determine spontaneous curvature directly from membrane shape in all-atom simulations.

The S-bilayer is constructed by duplicating the asymmetric bilayer of interest, flipping one copy upside down (i.e., rotating it by 180$^\circ$ about the $y$-axis), and joining the two bilayers along their $y$-edges to form a single periodic membrane (Fig.~\ref{fig:sbilayer}a). The two membrane halves therefore possess spontaneous curvatures of equal magnitude but opposite sign. Upon equilibration, the assembled membrane is free to bend while preserving periodicity and relaxes into the characteristic S-shaped configuration shown schematically in Fig.~\ref{fig:sbilayer}b. An important feature of the S-bilayer geometry is that the two continuous leaflets are equivalent by symmetry and therefore have equal average tensions. Consequently, a vanishing total membrane tension also implies vanishing average tensions in the individual leaflets, unlike in a conventional asymmetric bilayer.

Each asymmetric bilayer consisted of a CL-containing leaflet composed of a PC/PE/CL mixture, PE/PC equimolar, and a reference leaflet composed of an equimolar PE/PC mixture. The number of lipids in each leaflet was determined from the area-per-lipid values measured for the symmetric bilayers, such that the two leaflets had approximately the same total area.

The amount of CL in the leaflet containing CL was varied at 20\%, 50\% and 75\%, for both the monoanionic and dianionic forms of the lipid. Membranes containing 100\% cardiolipin could not be equilibrated because they were mechanically unstable.

To accurately resolve the membrane curvature, we constructed the S-bilayers with a large aspect ratio. The membranes had a typical width of \qty{8}{\nano\meter} along the $y$ direction and lengths ranging from \qty{25}{\nano\meter} to \qty{75}{\nano\meter} along the $x$ direction, the direction along which the membrane curvature was determined. The box size in the normal direction was around 16 nm.


\section{Results and discussion}

\subsection{Symmetric bilayers}
We begin by characterizing symmetric bilayers, which provide the reference systems for the subsequent analysis of asymmetric S-bilayers. We perform these simulations at a bulk ionic concentration of 150 mM. We use them to determine the area per lipid (APL), which is required to construct asymmetric bilayers with matched leaflet areas.

\begin{figure*}[t]
	\centering
	\begin{subfigure}{.37\linewidth}
		\includegraphics[width= \linewidth]{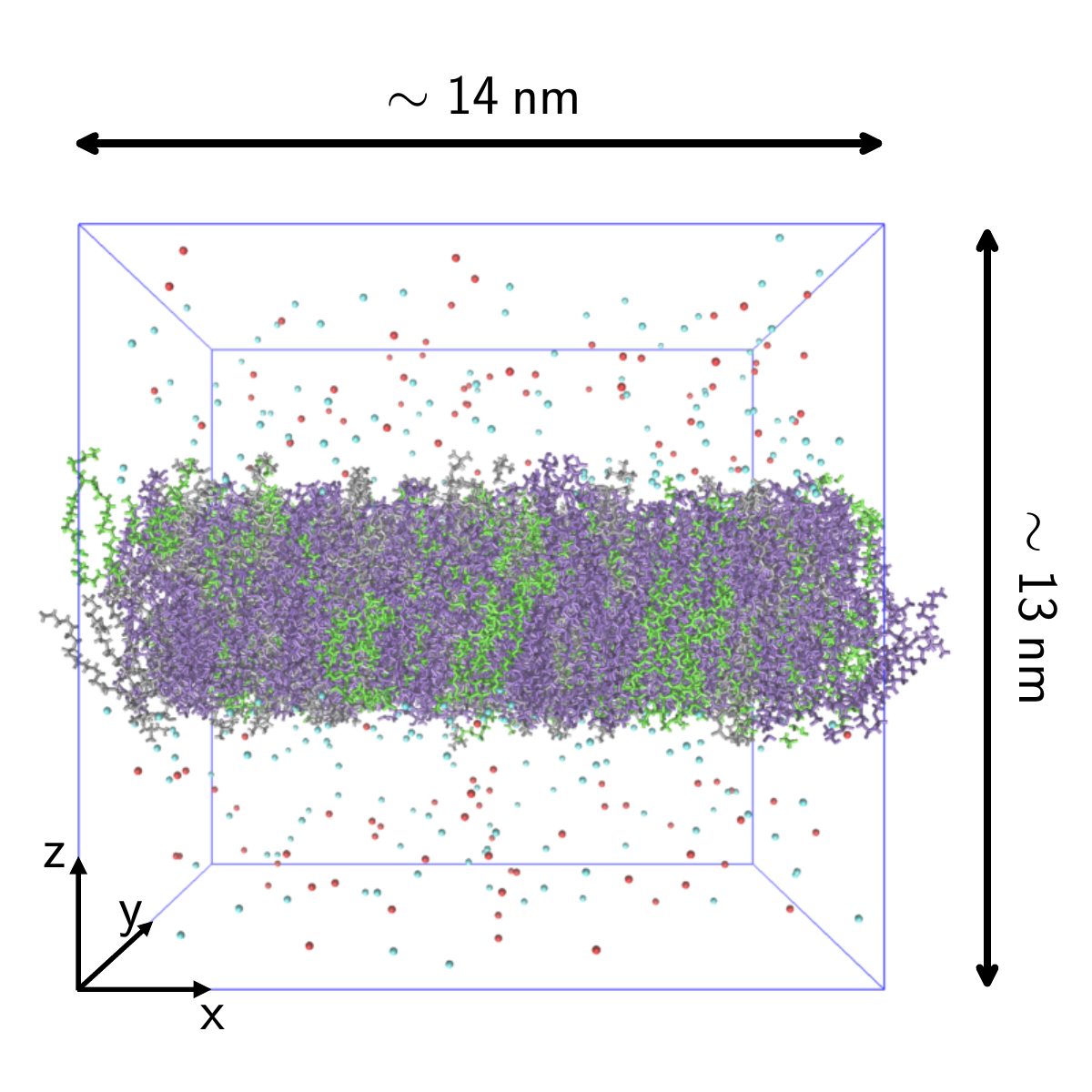}
		\caption{}
	\end{subfigure}
	\begin{subfigure}{.3\linewidth}
		\includegraphics[scale = 1]{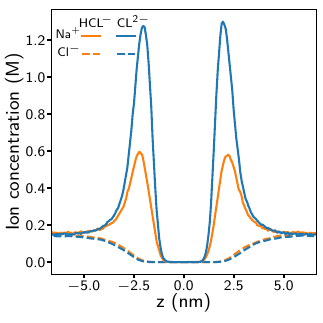}
		\caption{}
	\end{subfigure}
	\begin{subfigure}{.3\linewidth}
		\includegraphics[scale = 1]{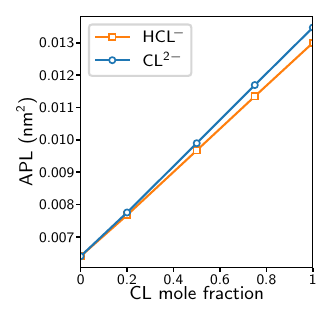}
		\caption{}
	\end{subfigure}
    \caption{\justifying(a) Snapshot of a symmetric bilayer containing 50\% monoanionic cardiolipin (HCL$^-$), with the remaining lipids consisting of equimolar amounts of PE and PC. Na$^+$ ions are shown in blue, Cl$^-$ ions in orange, PC in gray, PE in green, and CL in purple. Water molecules are omitted to improve clarity.  (b) Equilibrium Na$^+$ and Cl$^-$ concentration profiles normal to the 50\%-CL membrane for monoanionic (HCL$^-$) and dianionic (CL$^{2-}$) forms.  (c)  Area per lipid as a function of the cardiolipin mole fraction for monoanionic (HCL$^-$) and dianionic (CL$^{2-}$) cardiolipin.}
    \label{fig:APL}
\end{figure*}

Fig.~\ref{fig:APL}a shows a representative symmetric bilayer containing 50\% monoanionic cardiolipin (HCL$^-$), with PC, PE, and CL shown in gray, green, and purple, respectively. The corresponding ion concentration profiles are presented in Fig.~\ref{fig:APL}b. Ions form an electrical double layer in the vicinity of the membrane, screening its negative surface charge. The stronger accumulation of Na$^+$ ions around CL$^{2-}$ compared with HCL$^-$ reflects the higher surface charge density of the CL$^{2-}$-containing membrane. Away from the membrane, the Na$^+$ and Cl$^-$ concentrations approach the target bulk concentration of \qty{150}{mM}. 

The area per lipid (APL), shown in Fig.~\ref{fig:APL}c, increases steadily with cardiolipin content. Without cardiolipin, the APL is approximately \qty{0.65}{\nano\meter\squared}, which is consistent with the average molecular area of the two zwitterionic lipids, PE and PC~\cite{lis1982interactions}.  As the content of cardiolipin increases, so does the APL, reaching approximately \qty{1.30}{\nano\meter\squared} for pure HCL$^-$ and \qty{1.34}{\nano\meter\squared} for pure CL$^{2-}$. A cardiolipin molecule consists of four hydrocarbon chains and takes up approximately twice the space of a PE or PC lipid. At the same CL concentration, membranes containing CL$^{2-}$ have an APL that is approximately 2\% larger than those containing HCL$^-$. This very small increase can be attributed to the stronger electrostatic repulsion between the more highly charged CL$^{2-}$ headgroups. 

The measured APL values were then used to construct the asymmetric S-bilayers with similar leaflet areas, thereby minimizing structural perturbations in the region where the two membrane sections are joined.

\subsection{Spontaneous curvature}

\begin{figure*}

	\includegraphics[scale = 1]{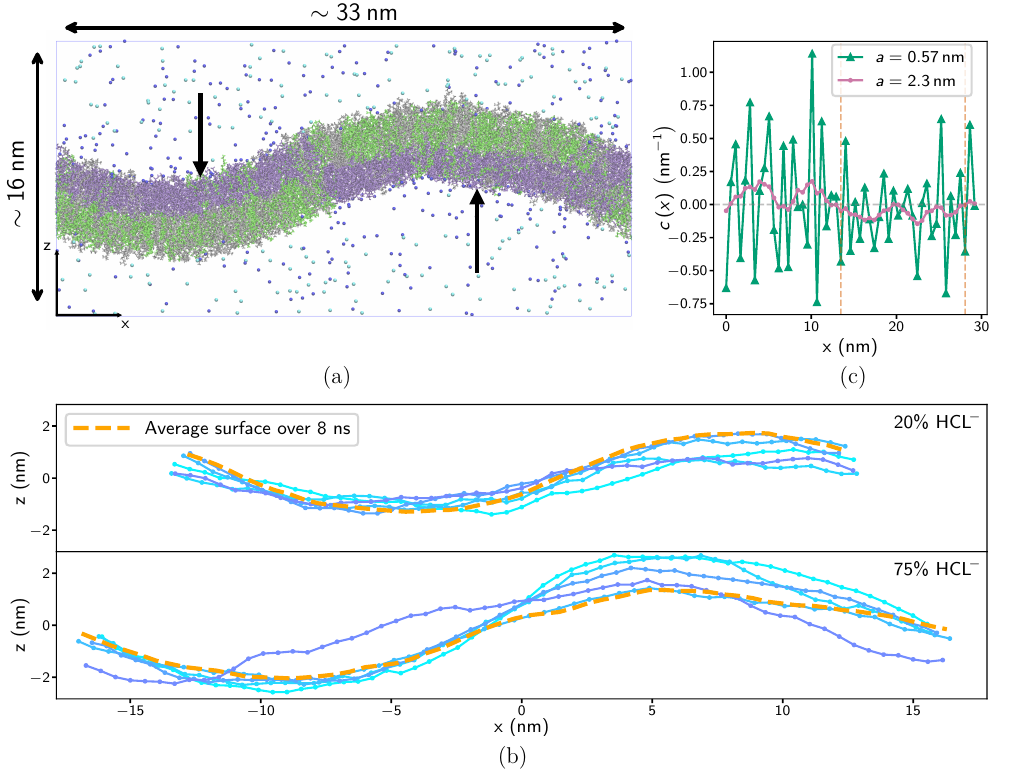}
    \caption{\justifying 
    (a) Snapshot of an equilibrated S-bilayer with 75\% HCL$^-$ in the CL-containing leaflet. PC, PE, and HCL$^-$ lipids are shown in gray, green, and purple, respectively. The membrane consists of two identical asymmetric bilayers with opposite orientations, which relax into the characteristic S-shaped configuration. The CL-containing leaflets are indicated by arrows.
    (b) Midplane profiles, $h(x)$, for membranes containing (top) 20\% and (bottom) 75\% HCL$^-$. Blue curves show instantaneous profiles at different times during the simulation, while the dashed orange curves show profiles averaged over an 8-ns time window.
    (c) Local curvature profile for a representative  configurations of the membrane containing 75\% HCL$^-$. The local curvature is calculated using Eq.~(\ref{eq:curvature}) and finite-difference spacings with $a=0.57$ nm (green curve, triangles) and $2.3$ nm (purple curve, circles). The vertical orange dashed lines show where the two bilayer halves join together. }
    \label{fig:sbilayer_snapshot}
\end{figure*}

Having characterized the symmetric bilayers, we now turn to the asymmetric S-bilayers constructed as described in the Methods. These systems confine CL to one leaflet, enabling the spontaneous curvature of the membrane to be determined. Fig.~\ref{fig:sbilayer_snapshot}a shows a snapshot of a representative S-bilayer containing 75\% monoanionic cardiolipin (HCL$^-$) in the CL-containing leaflet (indicated by the black arrows). Upon equilibration 
under tensionless boundary condition, the membrane relaxes into the characteristic S-shaped configuration, reflecting the opposite spontaneous curvatures of its two halves. 

To quantify the membrane shape, we determine the mean surface of the bilayer midplane. The surface is obtained by mapping the positions of the lipid-tail carbon atoms closest to the bilayer center onto a regular two-dimensional grid. Averaging this surface along the $y$ direction yields the one-dimensional midplane profile, which we describe in the Monge representation as the height function $z=h(x)$. Details of the interpolation procedure are provided in Appendix~\ref{ap:compute_h}.

Fig.~\ref{fig:sbilayer_snapshot}b shows representative instantaneous midplane profiles of membranes containing 20\% (top panel) and 75\% (bottom panel) HCL$^-$, respectively. The blue curves show the instantaneous profiles \(h(x)\) at various points during the simulation. In each panel, we also plot the membrane profile averaged over an 8-ns time window (orange dashed line). This time averaging process suppresses short-wavelength fluctuations while preserving the overall membrane shape, resulting in a smooth profile. The membrane containing 75\% HCL$^-$ shows a pronounced S-shaped deformation with relatively weak local fluctuations, whereas the membrane containing 20\% HCL$^-$ is considerably flatter, making thermal undulations and molecular-scale roughness more apparent.

To quantify the membrane curvature, one possible approach is to fit circular arcs to the two branches of the time-averaged midplane profile. Although conceptually simple, this method relies on nonlinear fitting and becomes unreliable for weakly curved or strongly corrugated profiles. We therefore adopt a local approach, in which the curvature is calculated from the derivatives of the midplane profile, averaged over the membrane and over time. A comparison between the two approaches is provided in Appendix~\ref{ap:circles}.

The local curvature of the midplane profile $h(x)$ is computed as
\begin{equation}
\label{eq:curvature}
c(x)=\frac{h''(x)}{\left[1+h'(x)^2\right]^{3/2}},
\end{equation}
where $h'(x)$ and $h''(x)$ denote the first and second derivatives of the midplane profile with respect to $x$.
The derivatives are evaluated using fourth-order finite differences with a finite-difference spacing $a$.

The choice of $a$ controls the spatial scale over which the curvature is resolved. Fig.~\ref{fig:sbilayer_snapshot}c compares the local curvature of the 75\% HCL$^-$ membrane obtained with a spacing $a=\qty{0.57}{\nano\meter}$ (green curve, triangles) and $a=\qty{2.3}{\nano\meter}$ (purple curve, circles).
The vertical orange dashed lines show where the two bilayer halves join together. 
The local curvature fluctuates strongly because of thermal undulations and molecular roughness. The larger spacing \(a=2.3\) nm (purple line, circles) suppresses short-wavelength fluctuations arising from the molecular nature of the membrane. The local curvature clearly changes sign across the junction between the two halves of the S-bilayer reflecting their opposite spontaneous curvatures.  We use $a=\qty{2.3}{\nano\meter}$ throughout this work.




Because the membrane is free to bend and relax toward its preferred curvature, the value of the local curvature \(c(x)\) fluctuates around a mean value equal to the spontaneous curvature of the bilayer, \(C_0\); therefore, we obtain the latter by averaging \(c(x)\) over \(x\) and over time.
The data must be processed before averaging.
First, since the two halves have opposite orientations, they have a different spontaneous curvature, of equal magnitude but opposite signs.
Thus, \(c(x)\) fluctuates around one of two different values depending on the location of \(x\) in the frame of reference of the S-bilayer. 
We set the convention that the right half is positively oriented and the left half is negatively oriented: we multiply the local curvatures by $-1$ in the region of the membrane that we identify as the left part before the averaging.

A second complication arises from lateral lipid diffusion, which gradually mixes the two membrane halves near their junction and blurs the boundary between them. With a typical lipid diffusion coefficient of $D \approx \qty{e-3}{\nano\meter\squared\per\nano\second}$~\cite{lopez2019}, this mixing extends over a few nanometers on the timescale of the production runs. To prevent the mixed regions from biasing the curvature measurement, they are excluded from the spatial average.

\begin{figure}
    \includegraphics[scale = 1]{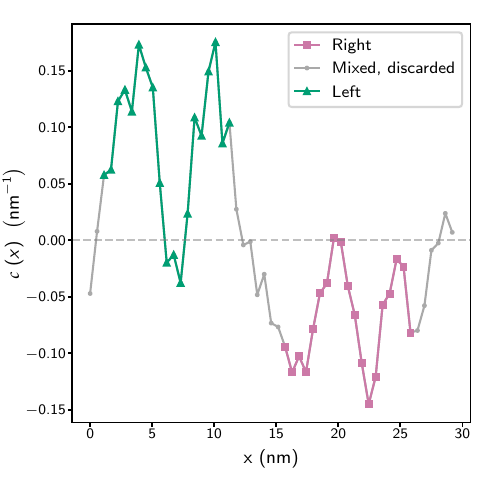}
    \caption{\justifying 
    Local curvature profile.
    The membrane is divided into left (green triangles), right (purple squares) and mixed (gray circles) regions. For the computation of the mean curvature $C_0$, the values of \(c(x)\) from the left region are multiplied by -1, those from the mixed regions are ignored. This local curvature profile is the same as the one shown in Fig.~\ref{fig:sbilayer_snapshot}c for \(a=2.3\) nm. }
    \label{fig:c_mix}
\end{figure}

Thus, at each instant, the local curvature values are classified according to their location in the left half, the right half, or the mixed regions of the membrane. Figure~\ref{fig:c_mix} illustrates this classification using the local curvature profile \(c(x)\) previously shown in Fig.~\ref{fig:sbilayer_snapshot}c for \(a=2.3\) nm. The curvature values assigned to the left half (green triangles) are multiplied by \(-1\) before averaging, those assigned to the right half (purple squares) are retained unchanged, and those in the mixed regions (gray circles) are excluded from the average.

The left half, the right half, and the mixed regions in-between are identified using the mixing parameter, a measure based on the original location of the lipids in the membrane. The definition of the mixing parameter, left and right regions, and the exclusion criterion are described in Appendix~\ref{ap:mixing}.

\begin{figure}
    \centering
    \includegraphics[scale = 1]{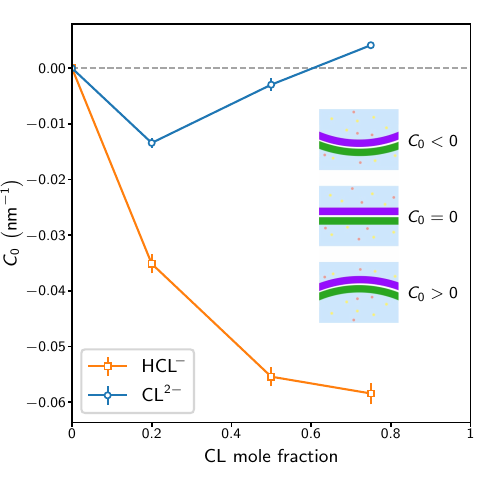}
    \caption{\justifying Spontaneous curvature as a function of the CL mole fraction. Orange squares correspond to monoanionic HCL$^-$, and blue circles to dianionic CL$^{2-}$. Error bars are obtained by reblocking the trajectories into five blocks. We define the curvature as negative when the CL-containing leaflet is on the concave side of the membrane and positive when it is on the convex side (see legend in Fig.~\ref{fig:sbilayer}).
   }
    \label{fig:Cs}
\end{figure}

The results are plotted in Fig.~\ref{fig:Cs}. The figure shows the curvature of the asymmetric membranes as a function of cardiolipin  mole fraction for monoanionic HCL$^-$ cardiolipin (orange plot) and dianionic CL$^{2-}$ cardiolipin (blue plot). Membranes with monoanionic cardiolipin exhibit a negative spontaneous curvature, with the magnitude of the curvature increasing with cardiolipin concentration, from approximately \qty{-0.030}{\per\nano\meter} (corresponding to a preferred curvature radius of about 33 nm) at 20\% HCL$^-$ to \qty{-0.055}{\per\nano\meter} (radius of 18 nm) at 50\% HCL$^-$. For 75\% HCL$^-$, the curvature plateaus. In contrast, the curvature of CL$^{2-}$ membranes displays a much weaker and non-monotonic dependence on the cardiolipin mole fraction. The spontaneous curvature initially becomes more negative, approximately \qty{-0.010}{\per\nano\meter} at 20\% CL$^{2-}$, then almost vanishes at 50\% CL$^{2-}$. At 75\% CL$^{2-}$, the curvature becomes slightly positive, with $C_0 \approx \qty{0.006}{\per\nano\meter}$, corresponding to a radius of curvature of approximately 150 nm.

\begin{figure}
    \centering
    \includegraphics[scale = 1]{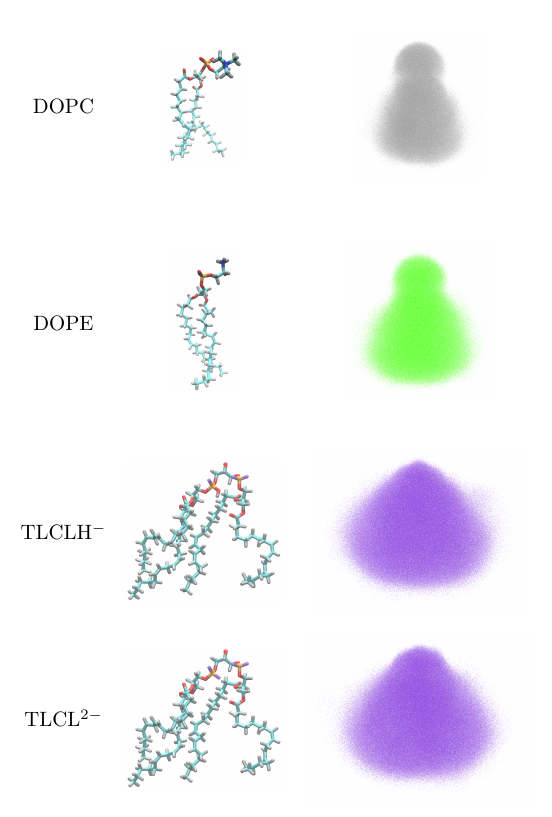}
    \caption{\justifying 
   Molecular shapes and conformational variability of the membrane lipids. Representative instantaneous configurations (left) of DOPC, DOPE, and cardiolipin (CL) in two protonation states, together with superpositions of configurations sampled at different times along the simulation trajectory (right). The superimposed configurations illustrate the conformational variability of each lipid and provide a qualitative representation of the molecular shape explored over time. The configurations are computed from the 50\% CL S-shape membrane. This is obtained by superposing the profiles of the lipids after aligning their center of mass and their head-tail vector. }
    \label{fig:shapes}
\end{figure}

To visualize the molecular origin of these trends, we examine the instantaneous shapes of the individual lipid species in the 50\% CL S-bilayer, as shown in Fig.~\ref{fig:shapes}. The left panels display representative snapshots of DOPC, DOPE, and cardiolipin in the two protonation states, while the right panels show superpositions of configurations sampled at different times along the trajectory, obtained after aligning each lipid center of mass and its head-to-tail vector. DOPC and DOPE exhibit relatively compact arrangements of their hydrocarbon chains. In contrast, cardiolipin contains four hydrocarbon chains and has a relatively small headgroup, giving it an approximately cone-like molecular shape with pronounced tail splay. Within the molecular-packing picture, such a geometry favors negative spontaneous curvature~\cite{israelachvili1976theory}. This tendency is counteracted by electrostatic repulsion between negatively charged headgroups, which increases the effective headgroup area. This effect is stronger for CL\(^{2-}\) than for HCL\(^{-}\), thereby suppressing the negative spontaneous curvature.
Interestingly, although the area per lipid differs by only about 2\% between the two protonation states (Fig.~\ref{fig:APL}c), their effects on spontaneous curvature differ substantially. This illustrates how relatively small changes in lipid packing can translate into pronounced changes in membrane curvature.

The weak spontaneous curvature of membranes containing fully deprotonated cardiolipin (CL$^{2-}$) is consistent with experimental observations of nearly vanishing curvature at physiological pH~\cite{10.1039/c5sm00577a}. 

The protonation-dependent behaviour is consistent with earlier experimental studies showing that local acidification induces invagination with strong negative curvature in a PE/PC/CL membrane.\cite{khalifat2008membrane}  At the same time, MD simulations of CL$^{2-}$-containing membranes show that the addition of physisorbed cations, Ca$^{2+}$~\cite{10.1021/acsnano.0c08614} or H$_3$O$^+$,\cite{konar2023} in the hydration layer of CL$^{2-}$ modifies the curvature from vanishing to negative. 

Finally, the results of Fig.~\ref{fig:Cs} are in good agreement with {\it in vivo} data reporting cristae apex curvature radii of approximately 12 nm.\cite{Strauss2008} This matches the curvature values measured here for protonated membranes containing more than 20\% CL. At the cristae apex, the local pH could be low and the curvature is high, suggesting that such geometry would be favored by an inner leaflet that is highly concentrated in protonated cardiolipin.

Overall, these results quantitatively capture the effect of cardiolipin concentration and protonation state on the curvature of the crista membrane. Particularly striking is the observation that, at high cardiolipin concentrations, electrostatic repulsion is sufficiently strong to suppress the intrinsic curvature associated with the conical molecular shape, resulting in a curvature that remains close to zero and may even become slightly positive. This result suggests that enrichment of a membrane leaflet with dianionic cardiolipin alone is unlikely to generate the pronounced negative spontaneous curvature characteristic of the highly curved tips of mitochondrial cristae. Instead, our findings demonstrate that protonation reduces headgroup repulsion, allowing the intrinsic conical shape to drive membrane curvature and potentially promote non-lamellar phase formation.\cite{GASANOV2018586} They support the hypothesis that partial protonation of cardiolipin provides a mechanism for tuning membrane curvature in response to the local proton environment.

\section*{Conclusion}

Using all-atom MD simulations with the S-bilayer geometry, we measured the spontaneous curvature of asymmetric membranes as a function of cardiolipin concentration and protonation state. Monoanionic HCL$^{-}$ induces a negative spontaneous curvature whose magnitude grows with CL content, whereas dianionic CL$^{2-}$ yields weak, near-zero or slightly positive curvature. Changing the protonation state thus changes the magnitude and, at high CL concentrations, even the sign of the preferred curvature, without any change in lipid composition.

This behavior follows from the unique molecular architecture of CL: four acyl tails borne by two ionizable headgroups give the lipid a cone-like shape that drives negative curvature, while electrostatic repulsion between the charged headgroups enlarges the effective headgroup area and pushes toward positive curvature. Protonation tunes the balance between these two effects. Cardiolipin protonation therefore provides a simple molecular mechanism to adjust crista membrane shape in response to the local proton environment.

\appendix
\section{Computing $h(x)$}\label{ap:compute_h}
The bilayer midplane is obtained by locally averaging, on a regular Cartesian grid, the $z$-positions of the lipid-tail carbon atoms closest to the membrane center, and then averaging over the $y$-direction to obtain $h(x)$.

\section{Comparison with the circle-fitting method}\label{ap:circles}

In this work, we determine the instantaneous mean curvature of  S-bilayers by spatially averaging the local curvature. An alternative  approach is to fit circular arcs to the two halves of the S-bilayer. 
Although conceptually simple, this approach relies on nonlinear optimization, which can be sensitive to the initial guess and may converge to local minima, particularly for weakly curved or strongly 
undulating membrane profiles. Nevertheless, for configurations where 
the fitting procedure yields reliable results, the method provides 
an independent means of validating our local curvature approach. 
We briefly present this comparison below.

\begin{figure}[h!]
			\begin{subfigure}{\columnwidth}
				\includegraphics[width = \columnwidth]{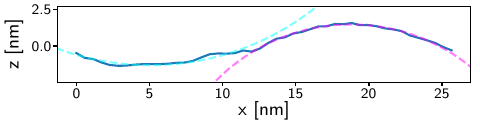}
				\caption{}
			\end{subfigure}
			\begin{subfigure}{\columnwidth}
				\includegraphics[width = \columnwidth]{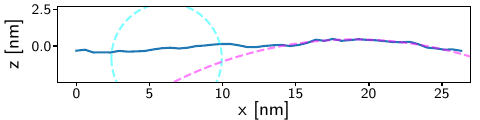}
				\caption{}
			\end{subfigure}
			\caption[Circle-fitting method: success and failure]{\justifying Circle-fitting method: success and failure. The 1D profile of the membrane (solid blue) is fitted with two circles (dashed). Sometimes, the shape of the membrane resembles an "S", and the fits are good (a). When the membrane profile deviates substantially from a circular arc, the fitting procedure can fail, as shown in panel (b) for the left half of the membrane.}
			\label{fig:good_bad}
		\end{figure}

We divide the membrane into left and right halves, and fit each half with a circle.
We would define the mean curvature \(C(t)\) of the membrane at time \(t\) as  the average of the inverse radii of the two circles: \(C(t) = (1/R_1 +1/R_2)/2\).
This method works well for some membrane configurations but becomes unreliable for others due to thermal fluctuations, membrane drift, lipid mixing, and molecular-scale roughness.
 Fig.~\ref{fig:good_bad} shows two instantaneous 1D profiles of an S-bilayer (solid blue) fitted with circles (dashed): in panel (a), the membrane has a canonical "S" shape and the fits are good. In panel (b), however, the membrane profile deviates substantially from a circular arc, resulting in a poor fit.

\begin{figure}
    \centering
    \includegraphics[scale = 1]{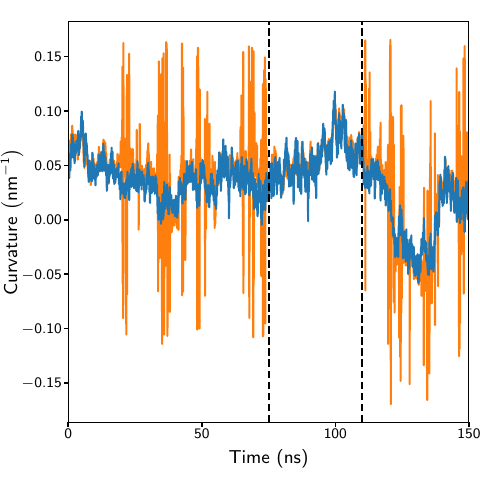}
    \caption{\justifying Comparison of the  local (described in the main text) and the circle-fitting method to measure the instantaneous mean curvature of an S-bilayer. The results of the local method are plotted in blue, the ones with circles in orange. The vertical dashed lines indicate a time window for which the two methods agree substantially.}
    \label{fig:placeholder}
\end{figure}

In particular, the method did not accurately measure the curvature of quasi-flat membranes. However, it still provided useful information in some frames, which could be compared to the results yielded by the local method.
Fig.~\ref{fig:placeholder} shows the instantaneous curvature of an S-bilayer as a function of time, measured using the local method (blue) or the circle-fitting method (orange). 
The latter displays nonphysical spikes in some regions, which correspond to the failed measurements on flat or otherwise deformed S-bilayers.
However, there are other regions where the non-local method yields accurate results, such as within the window of time delimited by the vertical dashed lines; and there the two methods agree substantially.

\section{Spatial averaging of the membrane curvature}\label{ap:mixing}
The instantaneous curvature is obtained by spatially averaging the local curvature over the membrane. Because the two halves of the S-bilayer have opposite orientations, the local curvature of the flipped half must enter the average with the opposite sign. Furthermore, lateral lipid diffusion gradually mixes the two halves near their junction, making the local orientation ambiguous. These mixed regions are therefore excluded from the spatial average.

\begin{figure}[t]
    \centering
    \includegraphics[width=0.85\linewidth]{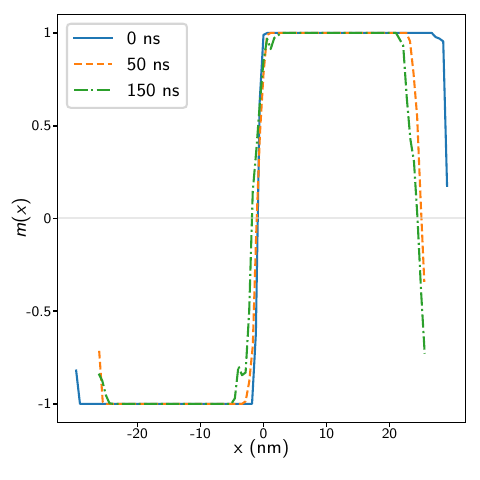}
    \caption{\justifying
    Influence of lipid mixing. Mixing parameter, Eq.~(\ref{eq:m}), along the S-bilayer at different times. Although some lipid mixing occurs during the simulation, it remains limited. The profiles are centered for comparison; their different spatial extents reflect differences in the total membrane length. These plots are obtained for the S-bilayer with 50\% of CL$^{2-}$.}
    \label{fig:mixing}
\end{figure}

To account for lipid mixing at the junction between the two halves of the S-bilayer, we define a mixing parameter
\begin{equation}
    m(x) = \frac{n_{\rm right}\left(x\right) - n_{\rm left}\left(x\right)}{n_{\rm right}\left(x\right) + n_{\rm left}\left(x\right)},
    \label{eq:m}
\end{equation}
where \(n_{\rm left}\) and \(n_{\rm right}\) denote the numbers of lipids in a narrow bin of about \qty{0.6}{nm} that originated from the left and right halves of the membrane, respectively. The parameter ranges from \(m=-1\), corresponding to a region containing only lipids from the left half, to \(m=1\), corresponding to only lipids from the right half. Mixed regions satisfy \(|m|<1\).
Fig.~\ref{fig:mixing} shows the mixing as a function of \(x\) in an S-bilayer at the start of the relaxation (0 ns, solid blue), at the start of sampling (50 ns, dashed orange) and the end of sampling (150 ns, dashed-dotted green). Lipid mixing increases with time but remains limited. $m(x)$ deviates from $\pm 1$ only in a narrow region around the junction between the two halves. 

To avoid bias from lipid mixing, only grid points that meet $|m(x)|= 1$
are included in the spatial average.

\section*{Author contributions} 
All authors designed the research. Y.C. performed the simulations. All authors discussed the results and wrote the manuscript.

\section*{Acknowledgments} 
The authors thank Markus S.\ Miettinen for valuable discussions.
M.K.\ acknowledges financial support from the Slovenian Research and Innovation Agency ARIS (contracts P1-0055 and J1-70038).	
Y.C. \ acknowledges support from CNRS-MITI.

\section*{Data availability}
 The Python code implementing the curvature measurement is available from the corresponding authors upon reasonable request.
 \section*{Declaration of interests}
 The authors have no conflicts of interest to declare that are relevant to the content of this article.
\bibliography{biblio}
\end{document}